\documentclass[aps,prl,reprint,superscriptaddress,nofootinbib,amsmath,amssymb,floatfix]{revtex4-2}
\makeatletter
\let\frontmatter@footnote@produce\frontmatter@footnote@produce@footnote
\makeatother

\usepackage{graphicx}
\usepackage{dcolumn}
\usepackage{bm}
\usepackage[usenames,dvipsnames]{xcolor}
\usepackage[colorlinks=true,linkcolor=blue!60!black,citecolor=blue!60!black,urlcolor=blue!60!black]{hyperref}

\newcommand{\Favg}{F_{\mathrm{avg}}}
\newcommand{\ket}[1]{|#1\rangle}

\newcommand{\Qone}{\ensuremath{\mathrm{Q}_1}}
\newcommand{\QC}{\ensuremath{\mathrm{Q}_\mathrm{C}}}
\newcommand{\Qtwo}{\ensuremath{\mathrm{Q}_2}}

\newcommand{\SMpage}[1]{\newpage\thispagestyle{empty}%
  \vspace*{-1in}\vspace*{-\topmargin}\vspace*{-\headheight}\vspace*{-\headsep}\vspace*{-\topskip}\vspace*{-1bp}%
  \noindent\hspace*{-1in}\hspace*{-\oddsidemargin}%
  \makebox[0pt][l]{\includegraphics[page=#1,width=\paperwidth,height=\paperheight]{supplement.pdf}}}

\begin{document}

\title{All-microwave CNOT through a strongly $ZZ$-coupled mediator transmon with hardware-aware optimal control}

\author{A. Glezer Moshe}
\thanks{These authors contributed equally to this work.}
\affiliation{Planckian srl, I-56127 Pisa, Italy}
\author{G. Menichetti}
\thanks{These authors contributed equally to this work.}
\affiliation{Planckian srl, I-56127 Pisa, Italy}
\author{M. Riccardi}
\thanks{These authors contributed equally to this work.}
\affiliation{Planckian srl, I-56127 Pisa, Italy}
\author{G. Colletta}
\affiliation{Planckian srl, I-56127 Pisa, Italy}
\author{D. De Bernardis}
\affiliation{Planckian srl, I-56127 Pisa, Italy}
\author{M. Guerini}
\affiliation{Planckian srl, I-56127 Pisa, Italy}
\author{R. Balice}
\affiliation{Planckian srl, I-56127 Pisa, Italy}
\author{A. Tarascio}
\affiliation{Planckian srl, I-56127 Pisa, Italy}
\author{V. Giovannetti}
\affiliation{Planckian srl, I-56127 Pisa, Italy}
\affiliation{NEST, Scuola Normale Superiore, Piazza dei Cavalieri 7, I-56127 Pisa, Italy}
\author{M. Polini}
\affiliation{Planckian srl, I-56127 Pisa, Italy}
\affiliation{Dipartimento di Fisica, Università di Pisa, Largo Bruno Pontecorvo 3, I-56127 Pisa, Italy}
\author{F. Caravelli}
\affiliation{Planckian srl, I-56127 Pisa, Italy}
\author{D. Szombati}
\email{dszombati@planckian.co}
\affiliation{Planckian srl, I-56127 Pisa, Italy}

\date{\today}

\begin{abstract}
Globally driven architectures reduce the wiring of superconducting processors by driving groups of qubits with shared
pulses. We demonstrate their entangling gate: an all-microwave CNOT between the edge transmons of a three-transmon
chain with fixed couplings. The middle transmon mediates it through $ZZ$ couplings of $-10.8$ and $-182$~MHz; the direct
coupling is $-1.6$~MHz. The edge qubits share one pulse envelope, optimized with the measured drive-line responses.
The 120-ns gate, 0.38 of the direct-coupling limit, has a fidelity of $0.950\pm0.011$ over 25 tomography runs, heralded
on the mediator.
\end{abstract}

\maketitle

\emph{Introduction.}---Fault-tolerant quantum computation is expected to require of order $10^5$--$10^6$ physical
qubits~\cite{Gidney2025,Webster2026}, compared with a few hundred in today's superconducting
processors~\cite{AbuGhanem2025}. Among the obstacles on this path~\cite{Mohseni2024,Croot2025}, control wiring is one of the most concrete: each transmon is addressed through its own microwave drive line and, if it is tunable, its own flux line, and every tunable coupler adds at least one more. The number of lines entering the cryostat therefore grows in proportion to the number of qubits, at two or more lines per qubit~\cite{Krinner2019,Krantz2019,Bardin2020}.

Much of this overhead comes from how the entangling interaction is implemented, which is constrained by a trade-off between speed and isolation. Two transmons coupled by a static $ZZ$ interaction $\zeta$ need at least the time $\pi/|\zeta|$ to realize a CNOT if this is their only interaction~\cite{Howard2023}. A fast gate thus requires a large $\zeta$; being always on, a large $\zeta$ also produces unwanted conditional phases and spectator errors while the qubits idle. Flux-tunable couplers
resolve the trade-off by switching the interaction on only during the gate~\cite{Yan2018,Collodo2020,Sung2021,Arute2019},
at the cost of one more circuit element per qubit pair and of fast flux control. Fixed-frequency processors activate a weak coupling with microwaves~\cite{Chow2013,Kandala2021,Sundaresan2020,Mitchell2021,Wei2022} and confine the qubit frequencies to narrow windows that fabrication must hit~\cite{Hertzberg2021, Pappas2024, Krizan2026}.

A driven mediator is an all-microwave alternative that needs neither flux pulses nor a tunable coupler: a third transmon with strong $ZZ$ couplings to both computational qubits.
Driving it through an excursion that depends on the state of the computational qubits, and back to its ground state,
generates the entangling interaction at a rate set by the mediator couplings rather than by the direct coupling, which
can therefore be kept small. Microwave-activated controlled-phase gates through a coupler reserved for the gate have been shown between fluxonium qubits~\cite{Simakov2023,Ding2023} and between fixed-frequency
transmons with suppressed static $ZZ$, with error detection on the coupler~\cite{Shirai2026}. Strong static $ZZ$ has
also been used directly as a gate resource, between two transmons~\cite{Long2021} and among the modes of a single
planar trimon circuit~\cite{Maurya2026}.

Mediated gates are also the natural entangling operation of globally driven architectures, which address the wiring
problem directly: shared control fields address whole groups of qubits~\cite{Lloyd1993,Benjamin2000,Benjamin2003}, so
the number of lines no longer scales with the number of qubits. In the proposal of Ref.~\cite{Menta2025} (see also Refs.~\cite{Cioni2026,Menta2026Building,Aiudi2026}), transmons of a few species have strong, always-on $ZZ$ couplings between neighbors, and each species is controlled by global pulses: the conditional shift of a transition, in place of individual addressing, selects the qubits on which a pulse acts, and two qubits of the same species interact through a qubit of another species. The mediator is thus itself one of the qubits of the array, driven by the line shared by all qubits of its species. Strong $ZZ$ couplings between transmons~\cite{Riccardi2026}, single-qubit gates through a shared drive line~\cite{Riccardi_GlobalLine} and entanglement by a global parametric drive on a common qubit~\cite{Yang2026} have been demonstrated. 

In the present Letter, we experimentally demonstrate the two-qubit operation of such a scheme~\cite{Menta2025} in its minimal form: a chain of three transmons in which the middle one mediates a gate between the two edge qubits. The three transmons are coupled only by fixed capacitances. At the chosen working point, these give the mediator strong and asymmetric static $ZZ$ couplings to its two neighbors, while the edge qubits are left only weakly coupled to each other. The gate is all-microwave: as under a global drive (although each transmon still has its own drive line), the two edge qubits receive the same envelope,  each at its own carrier frequency, and the mediator receives a second envelope. Both are designed by numerical optimal control in a model of the three transmons that includes the measured response of each drive line.

The best gate we achieve takes 120~ns, 0.38 of the minimum time that the direct coupling between the edge
qubits alone would need, and reaches an average gate fidelity $\Favg=0.950\pm0.011$ over 25 runs of process tomography,
with the shots post-selected on finding the mediator in $\ket{0}$ after the gate (heralding); the best run gives
$0.962(4)$, and $0.955(3)$ without heralding.

Time-resolved measurements of the truncated pulse follow the simulated
dynamics of all three transmons without free parameters. The experiment shows that the entangling operation of a globally driven processor can be made fast with fixed couplings and microwave drives alone.

\begin{figure*}[t]
\includegraphics[width=\textwidth]{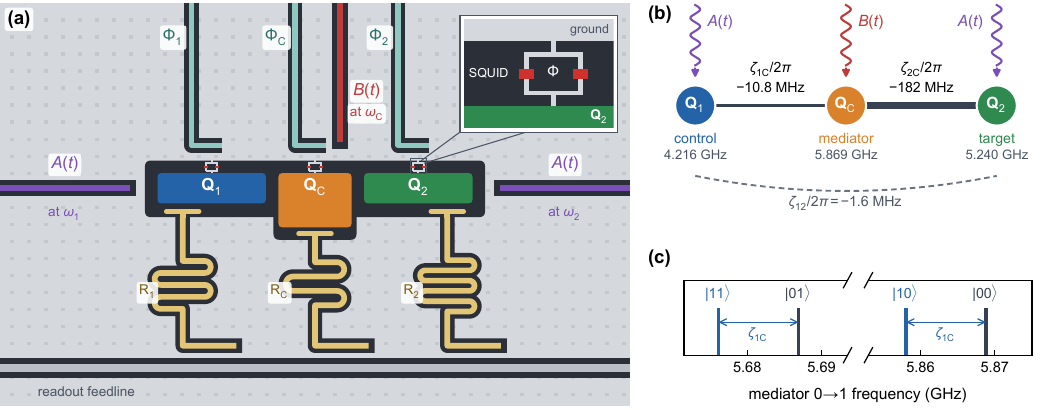}
\caption{Device and gate scheme. (a) Schematic layout of the three-transmon chain. The islands of the grounded
transmons \Qone{} (control), \QC{} (mediator) and \Qtwo{} (target) are coupled capacitively to each other. Each transmon has a superconducting quantum interference device (SQUID) that connects it to ground
(inset), a flux line ($\Phi_j$), a drive line (labeled $A$ or $B$) and a readout resonator (R$_j$) coupled to a common feedline. (b) Schematic of the static $ZZ$ couplings at the working point and drive scheme of the device. (c) Transition frequency of the
mediator for the four computational states $\ket{n_1 n_2}$ of control and target, from the measured couplings
[Eq.~(\ref{eq:wm})]; the line of $\ket{11}$ is not measured, and the circuit model shifts it by a
three-body term of $-15$~MHz.
}
\label{fig:device}
\end{figure*}

\textit{Device.---}The device [Fig.~\ref{fig:device}(a)] is a chain of three capacitively coupled, flux-tunable
transmon qubits~\cite{Koch2007}. We park them at fixed flux, with the control \Qone{} at $\omega_1/2\pi=4.216$~GHz, the mediator
\QC{} at $\omega_\mathrm{C}/2\pi=5.869$~GHz and the target \Qtwo{} at its upper sweet spot, $\omega_2/2\pi=5.240$~GHz. The flux lines serve only to choose this working point and to calibrate the drive lines~\cite{SM}; no flux pulse is applied during any gate.
At this working point the anharmonicities are $\alpha/2\pi=-292$, $-281$ and $-314$~MHz, the
energy-relaxation times $T_1=32$, $13$ and $16~\mu$s, and the Ramsey times $T_2^*=1.4$, $2.9$ and $6.6~\mu$s  for \Qone{}, \QC{} and \Qtwo{} respectively. The
short $T_2^*$ of \Qone{} and \QC{} results from parking them $0.24\,\Phi_0$ and $0.10\,\Phi_0$ ($\Phi_0=h/2e$) below their respective sweet spots, to avoid two-level-system defects
and to minimize the $ZZ$ coupling between the edge qubits \Qone{} and \Qtwo{}.

The readout, amplified by a traveling-wave parametric amplifier, reaches average assignment
fidelities of $94.5\%$, $83.5\%$ and $87.2\%$~\cite{SM}.

\textit{Model.---}We model the device as three capacitively coupled
transmons with three levels each (Details in End Matter). On the computational states the static Hamiltonian $H_0$ is diagonal
and set by the dressed frequencies $\omega_j$ and the $ZZ$ shifts $\zeta_{jk}$ of each pair with the third transmon in
$\ket{0}$~\cite{SM}. Ramsey and spectroscopic measurements give $\zeta_{1\mathrm{C}}/2\pi=-10.75(3)$~MHz,
$\zeta_{2\mathrm{C}}/2\pi=-181.9(4.4)$~MHz and $\zeta_{12}/2\pi=-1.57(4)$~MHz. The direct control--target coupling is
weak: for a fixed $ZZ$ coupling and drives near the qubit frequencies, as here, a CNOT takes about
$\pi/|\zeta_{12}|\approx320$~ns~\cite{Howard2023,SM}.
The transition frequency of the mediator depends on the state of both computational qubits
[Fig.~\ref{fig:device}(c)],
\begin{equation}
\omega_\mathrm{C}(n_1,n_2)=\omega_\mathrm{C}+\zeta_{1\mathrm{C}}\,n_1+\zeta_{2\mathrm{C}}\,n_2 .
\label{eq:wm}
\end{equation}
A mediator drive centered at $\omega_\mathrm{C}=\omega_\mathrm{C}(0,0)$, in a band narrower than
$|\zeta_{2\mathrm{C}}|$ but wider than $|\zeta_{1\mathrm{C}}|$, excites the mediator only when the target is in
$\ket{0}$, for both states of the control, and returns it to $\ket{0}$. With the target in $\ket{1}$ the mediator stays in $\ket{0}$ and contributes no phase; a CZ needs only this
difference between the two target states.
The circuit model also predicts a three-body shift of $\omega_\mathrm{C}(1,1)$, which we have not
measured~\cite{SM}; it does not affect the gate, because it shifts a transition that already lies outside the band of
the mediator drive.
While the mediator is excited, the control precesses at a frequency shifted by $\zeta_{1\mathrm{C}}$, so that control and target acquire a conditional phase at a rate set by $\zeta_{1\mathrm{C}}$ rather than by $\zeta_{12}$.

\textit{Shared-envelope drive.---}Each transmon has its own drive line, on which the generator plays $\mathrm{Re}[z_j(t)\,e^{i\omega_jt}]$, with the complex envelope $z_j$ representing the output of the generator channel ($|z_j|=1$ at $+5$~dBm). The lines of control and target play the same envelope, $z_1=z_2=A=A_x+iA_y$, and the line of the mediator plays
$z_\mathrm{C}=B=B_x+iB_y$. The drive Hamiltonian $H_d$ [Eq.~(\ref{eq:Hd}), End Matter] contains the measured response of each
drive line and the crosstalk between the lines.

\begin{figure}[t]
\includegraphics[width=\columnwidth]{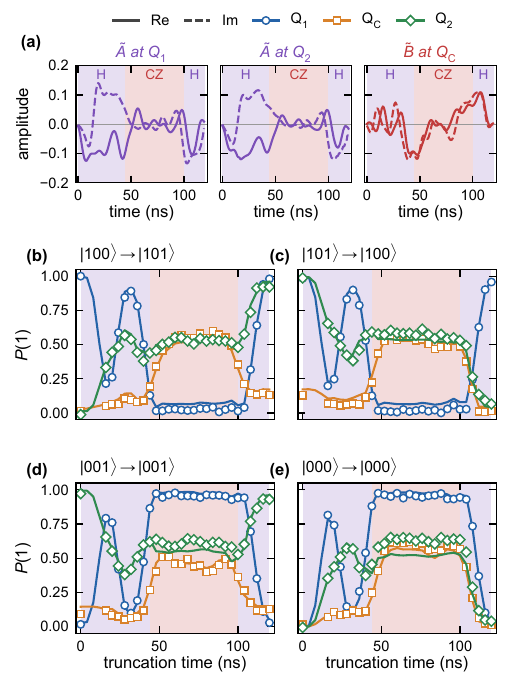}
\caption{Gate dynamics. (a) Envelopes of the optimized 120-ns CNOT that reach the transmons, $\tilde z_j=h_j\ast z_j$
[Eq.~(\ref{eq:Hd})]: $\tilde A$ at the control (left) and at the target (center), which differ because the two lines
have different responses, and $\tilde B$ at the mediator (right); solid lines show the real and dashed lines
the imaginary part. (b)--(e)
Measured excited-state populations of \Qone{} (control), \QC{} (mediator) and \Qtwo{} (target) after the pulse is truncated at the time on the horizontal
axis, for four input states $\ket{n_10n_2}$ (symbols; the titles give input and ideal output), and Lindblad
simulation of each truncated pulse (lines, no free parameters). Statistical error bars ($0.013$--$0.017$) are smaller than the
symbols~\cite{SM}.  The shading indicates the different stages of the pulse, with rotations H induced by $A$ (purple) and CZ induced through the mediator
(red).}
\label{fig:dynamics}
\end{figure}

We design $A$ and $B$ envelopes by gradient-based optimal control~\cite{Khaneja2005,Glaser2015} of the dynamics generated by the static Hamiltonian $H_0$ of the three transmons (three levels each, including the $ZZ$ couplings)
and the drive Hamiltonian $H_d$ [Eq.~(\ref{eq:Hd})]~\cite{SM}, so that leakage to the
non-computational levels is suppressed by the optimization itself. 
Inside the optimization, the control segments (piecewise constant, 4~ns) are passed through a low-pass
filter ($120$~MHz for the 120-ns gate) and through the measured frequency response of each drive
line before they act on the transmons~\cite{SM,Motzoi2011,Gustavsson2013}, such that distortions in the waveform induced by the generator or the wiring inside the cryostat are compensated by construction. The optimization maximizes the process fidelity with the CNOT on the four computational states of control
and target with the mediator in $\ket{0}$ [Eq.~(\ref{eq:Fg})], with a penalty on leakage out of these states. It
starts from a Hadamard--CZ--Hadamard sequence and then refines both envelopes jointly (End Matter).
Single-qubit $Z$ rotations are not part of the model: they are calibrated in the experiment and applied as
virtual $Z$ gates~\cite{McKay2017}. The resulting 120-ns pulse
[Fig.~\ref{fig:dynamics}(a)] has a simulated $\Favg=0.9996$ without decoherence, and $0.958$ in a Lindblad simulation
with the measured $T_1$ and $T_2^*$.

\textit{Gate dynamics.---}To test whether the gate follows the designed trajectory, we truncate the pulse every 4~ns
and measure the populations of all three transmons after each truncation, for four computational input states
[Fig.~\ref{fig:dynamics}(b)--(e)]. The data follow the simulation of the truncated pulse without free parameters
(rms deviation $0.040$; the largest deviation, an excess of up to $0.13$ in the target population while the
mediator is excited, is discussed in~\cite{SM}) and show three stages. During the first $\approx45$~ns, the shared envelope rotates the control by $\approx\pi$ and the target by $\approx\pi/2$ about an axis in the
equatorial plane. During the next $\approx55$~ns, the computational qubits are nearly static while $B$ drives
the mediator to $\approx50\%$ excitation and back; this stage accumulates the conditional phase. In the last
$\approx20$~ns, $A$ returns the control to its initial state and completes the target rotation, and the mediator ends
in $\ket{0}$. The simulated populations include the independently
measured readout crosstalk~\cite{SM}: at these readout settings an excited target adds $0.15$ of its population to the measured population of the
mediator, which produces the mediator signal at $t=0$ when the target is in $\ket{1}$
[Figs.~\ref{fig:dynamics}(c) and \ref{fig:dynamics}(d)], and an excited mediator adds $0.23$ of its population to that
of the target.

\begin{figure*}[t]
\includegraphics[width=\textwidth]{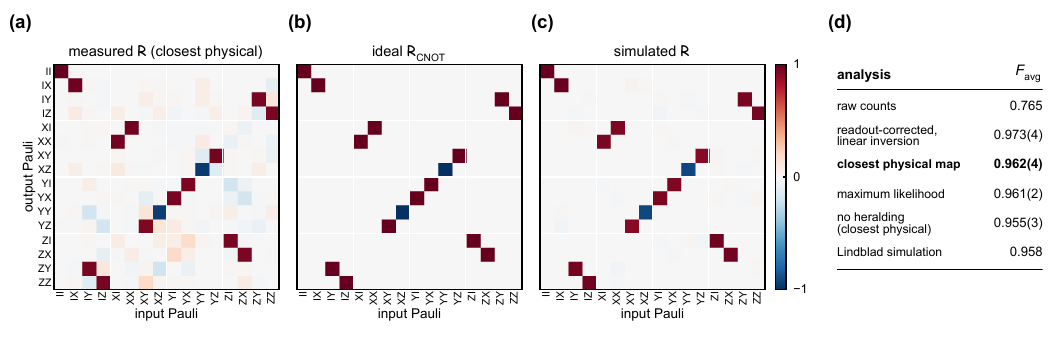}
\caption{Process tomography of the 120-ns CNOT, heralded on the mediator in $\ket{0}$. (a) Measured Pauli transfer
matrix (closest physical map); the first letter refers to the control, the second to the target. (b) Ideal CNOT. (c) Lindblad simulation of the pulse with the measured $T_1$ and $T_2^*$. (d) $\Favg$ for the analyses described in
the text and in~\cite{SM}. Numbers in parentheses are bootstrap standard deviations (statistical).
}
\label{fig:ptm}
\end{figure*}

\textit{Process tomography.---}We characterize the gate by two-qubit process tomography~\cite{Chuang1997,Chow2012}:
36 input states times 9 measurement bases, with the mediator
starting in $\ket{0}$ and all three transmons read out after the gate. We keep the shots in which the mediator is found
in $\ket{0}$ (heralding). We correct these with a
joint $4\times4$ assignment matrix of control and target, built from interleaved calibration shots that
pass the same herald~\cite{SM}. We reconstruct the Pauli transfer matrix
$\mathcal{R}$ by linear inversion, project it onto the closest completely positive, trace-preserving
map~\cite{Knee2018}, and compute $\Favg=(4F_{\mathrm{pro}}+1)/5$ with
$F_{\mathrm{pro}}=\mathrm{Tr}(\mathcal{R}_{\mathrm{CNOT}}^{T}\mathcal{R})/16$~\cite{Nielsen2002}. For the 120-ns gate the virtual $Z$ rotations are $\approx-76^\circ$ on the target before the gate and $\approx-76^\circ$ on the control after it.
Each run uses angles fitted on an earlier run, not on its own data. Errors of the pulses that prepare the input states and rotate the measurement basis are not corrected for and are included in the quoted infidelity~\cite{SM}.

For the 120-ns gate the best run gives $\Favg=0.962(4)$ [Fig.~\ref{fig:ptm}; statistical error]; over 25 runs in five days, the mean is $0.950\pm0.011$~\cite{SM}. Heralding discards $32\%$ of the shots, the same fraction as for calibration shots without
a gate: the loss is set by the strict readout threshold of the mediator and not by the gate, which leaves the mediator
excited in only $0.6(6)\%$ of the shots. An analysis of all shots gives $\Favg=0.955(3)$.

\begin{figure*}[t]
\includegraphics[width=\textwidth]{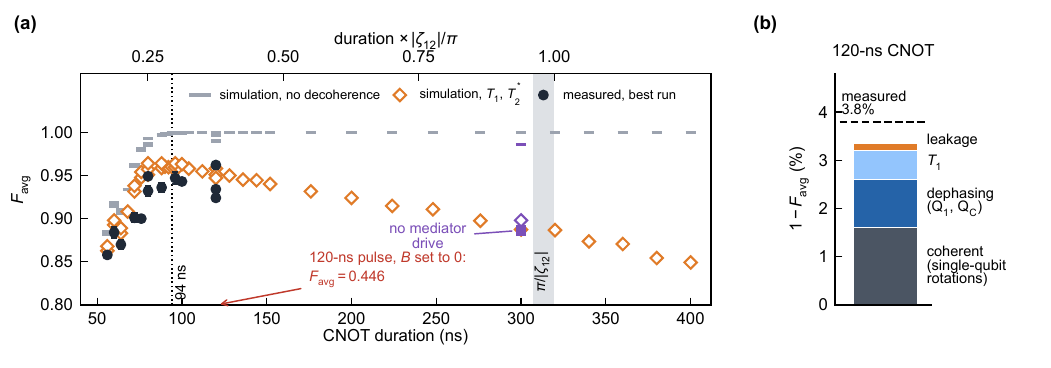}
\caption{Gate speed and error budget. (a) Best $\Favg$ (closest physical, heralded, readout-corrected) of every CNOT pulse vs duration
(circles), with the Lindblad simulation (diamonds) and the simulation without decoherence (bars). The square is a
300-ns CNOT optimized with $B\equiv0$. The arrow marks the 120-ns pulse played
with $B$ set to zero. Diamonds and bars without a measured point: simulated duration scan with the
constraints of the short pulses (see End Matter), best pulse at each
duration (purple bar and diamond: the 300-ns pulse with $B\equiv0$). Dotted line: 94~ns, the shortest CNOT of the scan with
$\Favg\ge0.999$ without decoherence~\cite{SM}. Gray band: $\pi/|\zeta_{12}|$ for the two measured values of
$\zeta_{12}$; the top axis gives the duration in these units. (b) Error budget of the 120-ns gate~\cite{SM}. Dashed line:
measured $1-\Favg$.}
\label{fig:speed}
\end{figure*}

\textit{Gate speed.---}Figure~\ref{fig:speed}(a) shows the best $\Favg$ of 14 pulses with durations from 56 to
300~ns, all measured with the same protocol. Between 80 and 120~ns the gates reach $0.92$--$0.96$, within $3\%$ of the simulation; the best gates shorter than 120~ns reach $0.949(3)$ at 80~ns and $0.947(7)$ at 96~ns.
Below 80~ns the simulated fidelity itself drops, and the measurement follows. The conditional phase
accumulates at a rate set by $\zeta_{1\mathrm{C}}$ and only while the mediator is excited, which sets a floor
on the duration ($\approx50$~ns here); on top of it, the amplitude and bandwidth limits fix the time needed to excite the mediator selectively and to rotate the target, and at shorter durations these steps no longer fit.
Optimizing the CNOT in simulation at each duration, with the line kernels, a 100-MHz low-pass and
$|A|,|B|\le0.21$, we find that without decoherence it reaches $\Favg\ge0.999$ from 94~ns, $0.29$ of
$\pi/|\zeta_{12}|$ [dotted line in Fig.~\ref{fig:speed}(a); End Matter].
Two control experiments confirm that the gate relies on the mediator drive. Playing the 120-ns pulse with $B$ set to zero, and everything else unchanged, reduces $\Favg$ to $0.446(3)$. Without the mediator drive, the conditional phase must come from the direct coupling, which needs $\pi/|\zeta_{12}|\approx{}$320~ns: a CNOT optimized with $B\equiv0$ at 300~ns reaches $0.886(4)$ (simulated $0.898$).

\textit{Error budget.---}Of the $3.8(4)\%$ error of the best run [Fig.~\ref{fig:speed}(b)], $1.6\%$ is coherent. The incoherent error per gate,
$1.75(14)\%$, is from the decay of the unitarity~\cite{Wallman2015} over up to 16 repeated gates, measured five days after the best run~\cite{SM}. Together they account for $\approx3.3\%$, consistent with the measured error within its uncertainty, which the projection onto physical maps alone overestimates by $\approx0.7\%$~\cite{SM}.

The coherent part, obtained from a fit of the measured map with a unitary error after the ideal gate, is dominated by
single-qubit rotations: $11.5^\circ$ about $X$ on the control and $\approx9^\circ$ about an axis in the $XY$ plane on
the target. They cannot be removed with virtual $Z$ gates, but could be absorbed into single-qubit gates before and
after the CNOT. Energy relaxation contributes $\approx0.6\%$. Leakage of control and target contributes
$\approx0.14\%$ (End Matter). The remaining $\approx1.0\%$ is dephasing of the control and of the mediator. The control is parked away from its
sweet spot and sees low-frequency flux noise~\cite{Bylander2011}: its Ramsey decay is nearly Gaussian, and its
frequency jumps by about $\pm0.5$~MHz on time scales from seconds to minutes, during most runs~\cite{SM}.
The same jumps set the run-to-run variation of $\Favg$: between runs, the calibrated control phase moved between
$-62^\circ$ and $-84^\circ$.

\textit{Discussion.---}These results show that (i) strong static $ZZ$ coupling to a driven mediator can replace direct coupling as the entangling resource of a CNOT gate, (ii) optimal control methods that include the line response can successfully engineer the gate dynamics and (iii) two computational qubits can share one control envelope.
The mediator returns
to its ground state in $99.4(6)\%$ of the shots. With a direct coupling only, optimal control reached a similar
fidelity, $0.965$, at $1.32\,\pi/|\zeta|$~\cite{Howard2023}. Because the mediator couplings act only while the
mediator is excited, the gate speed does not rely on the direct coupling, which can be designed close to zero to
remove the idle crosstalk between the computational qubits; in the present device it still contributes up to
$\approx70^\circ$ of conditional phase during the 120-ns gate.
In the model with $\zeta_{12}$ set to zero and all other couplings unchanged, the CNOT optimized with
the constraints of the short pulses reaches $\Favg\ge0.999$ at 88~ns instead of 94~ns, and its fidelity
with $T_1$ and $T_2^*$ is unchanged ($\approx0.96$)~\cite{SM}.
Since the gate speed is set by the mediator couplings, larger mediator couplings should allow faster gates: the weaker
one is $10.8$~MHz here, while $ZZ$ couplings of several hundred MHz have been engineered~\cite{Riccardi2026}.
In the driven coupler of Ref.~\cite{Shirai2026}, where a CZ reached $0.997$ in 140~ns, the static couplings are
suppressed and the conditional shift is a dispersive shift of a coupler transition. Our scheme uses separate transmons with plain capacitive couplings, and a mediator that is excited
and returned to its ground state.

As a building block for larger processors, the gate has two properties. First, nothing is tuned during operation.
The only coupling elements are capacitances, so a chain or lattice built this way needs no coupler flux lines, and with
fixed-frequency transmons, whose frequencies can be trimmed after fabrication~\cite{Hertzberg2021,Pappas2024,Krizan2026}, it needs no flux lines at all.
Second, the two computational qubits use one envelope. With distinct carriers, as here, the two tones can be combined
on one line, as in frequency-multiplexed control~\cite{Matsuda2026}. With qubits of one species at a common frequency,
a single on-chip line that branches to them delivers the pulse~\cite{Riccardi_GlobalLine}. The price is that the always-on couplings to the mediator make every transition frequency depend on the state of the neighbors: in an array, a qubit with $k$
neighbors has up to $2^k$ conditional frequencies~\cite{Riccardi2026}. Pulses must then be designed for this spectrum,
or be robust to its spread~\cite{Aiudi2026}.

The demonstration has three limitations, which also point to concrete next steps. First, the global drive is only emulated.
Since a CNOT is not symmetric under exchange of control and target, the shared envelope must act differently on them;
here, their different frequencies (hence $ZZ$ couplings), Rabi rates and phases (a virtual $Z$ on the target) provide
this asymmetry. Under one global field, qubits of the same species share frequency and phase~\cite{Menta2025}, so the
asymmetry would have to be designed into their couplings. Second, most of the error is not intrinsic to the mediated interaction: removing the
fitted single-qubit rotations would bring the gate to an estimated $\approx0.98$, and operating the computational
qubits near their sweet spots would remove the phase drift of the control. Third, process tomography includes
preparation and measurement errors~\cite{SM}. With improved mediator readout, heralding could also convert decay of the mediator into
detectable erasures~\cite{Kubica2023,Levine2024,Shirai2026}.

With strong capacitive $ZZ$ coupling~\cite{Riccardi2026} and shared drive lines~\cite{Riccardi_GlobalLine}, the
mediated CNOT adds the entangling gate to the hardware primitives of globally driven architectures demonstrated so far. Combining the three on one device, with fixed-frequency qubits and one line per species, is the next step.

\begin{acknowledgments}
\textit{Acknowledgments.---}We acknowledge the Israeli Quantum Computing Center (IQCC) for hosting our devices.
D.~De~Bernardis is now at CNR-INO; his contributions to this article were made while at Planckian.
\end{acknowledgments}

\textit{AI Use Disclosure.---}Claude Opus 5.5 and Claude Fable 5.2 (Anthropic) were used to write and
debug the code for the simulations, the pulse optimization, the data analysis and the figures, to help
draft and edit the text, and to check its consistency with the data. All figures were initially produced by this
code from measured and simulated data, and postprocessed by the authors. The authors directed this work, checked all code, results and
text, and take full responsibility for the content.

\textit{Data Availability.---}The data that support the findings of this article are available from the authors upon
reasonable request.

\textit{Conflicts of Interest.---}
A.G.M., G.M., M.R., G.C., M.G., R.B., A.T., V.G., M.P., F.C. and D.S. are funded by Planckian srl, which develops quantum computing hardware and globally controlled superconducting architectures. M.P. and V.G. are co-founders of Planckian srl. M.P., V.G., M.R., G.M., F.C., A.T. and G.C. are shareholders of Planckian srl. 

\bibliography{refs}

\onecolumngrid
\vspace{1.5em}
\begin{center}\textbf{End Matter}\end{center}
\vspace{0.5em}
\twocolumngrid

\textit{Appendix A: Model and drive Hamiltonian.---}We describe the three transmons as a lumped circuit with fixed capacitances,
quantize it numerically and keep three levels per transmon in the dressed basis~\cite{SM}. Starting from the design
values, we fit its parameters to the measured qubit frequencies, anharmonicities and $ZZ$ couplings, to account for
deviations of the fabricated device from the design; design and fitted values are given in~\cite{SM}.
 In the laboratory frame, without rotating-wave approximation, the drive Hamiltonian is
\begin{equation}
\begin{aligned}
\frac{H_d(t)}{\hbar}&=\sum_{j=1,\mathrm{C},2}\Omega_j\,\mathrm{Re}\!\left[\tilde z_j(t)\,e^{i\omega_jt}\right]D_j ,\\
D_j&=\mathcal N_j\sum_{i=1,\mathrm{C},2}\kappa_{ij}\,\hat n_i ,
\end{aligned}
\label{eq:Hd}
\end{equation}
where $\tilde z_j(t)=(h_j\ast z_j)(t)$ is the envelope that reaches the chip: the convolution of $z_j$ with the kernel
$h_j$ of line $j$, which describes the signal generator and the drive line. Line $j$ couples to the charges $\hat n_i$
of all three islands with coefficients $\kappa_{ij}$ (drive crosstalk), computed without free parameters from the
circuit, and $\mathcal N_j$ makes $\Omega_j$ the measured Rabi rate per unit amplitude~\cite{SM}.

\textit{Appendix B: Pulse optimization.---}Each quadrature is optimized as piecewise-constant segments of 4~ns, although the generator can
change its output every 1~ns: 4~ns is the shortest block that it streams, so all gate durations are multiples of 4~ns
(30 segments for the 120-ns gate), and the segments are resampled at 1~ns before they are played. Measured transfer functions have been built into optimal control for a single transmon~\cite{Wu2020}; here they enter a three-transmon gate. The line
responses were measured with each transmon as a sensor of its own drive, and verified with random test pulses~\cite{SM}. The optimization maximizes the process fidelity
\begin{equation}
F_\mathrm{pro}=\frac{1}{16}\left|\mathrm{Tr}\!\left(U_\mathrm{T}^\dagger W\right)\right|^2 ,
\label{eq:Fg}
\end{equation}
where $W$ is the propagator of $H_0+H_d$ over the gate, computed in the laboratory frame and restricted to the four
computational states of control and target with the mediator in $\ket{0}$, and $U_\mathrm{T}$ is
CNOT(\Qone{}$\to$\Qtwo{}) on these states. This is the quantity that we measure by process tomography, written for a unitary map.
The cost $1-F_\mathrm{pro}+\mu L$ adds a penalty on the leakage $L=1-\mathrm{Tr}(W^\dagger W)/4$ out of these
states, with $\mu=5$. For the 120-ns pulse, each quadrature of the 4-ns segments is bounded by $0.1$ of full scale; the low-pass filter and the line kernels let the envelopes at the transmons exceed it
[Fig.~\ref{fig:dynamics}(a)]. The
optimization starts from a Hadamard--CZ--Hadamard sequence: two 24-ns segments in which only $A$ is on,
optimized to make a Hadamard on the target and to leave the control unchanged although $A$ drives both, and a 72-ns
segment in which only the mediator is driven, optimized to make the CZ. Each segment is optimized separately, up to
single-qubit $Z$ phases. All four quadratures are then refined jointly over the whole gate against the exact
CNOT. The gradient is computed exactly through the filter and the kernels, and the controls are updated by a quasi-Newton method with the
amplitude bounds as box constraints~\cite{SM}.

\textit{Appendix C: Simulated gate durations.---}In simulation, a CZ generated by the mediator drive alone reaches $\Favg=0.999$ at 68~ns for complex
amplitudes $|A|,|B|\le0.25$~\cite{SM}. For the CNOT, which also requires the target rotation, we scanned
the duration in simulation with the constraints of the short pulses (line kernels, 100-MHz low-pass, $|A|,|B|\le0.21$)
[Fig.~\ref{fig:speed}(a)]: without decoherence the fidelity reaches $0.996$ at 88~ns and $\Favg\ge0.999$ from 94~ns
(dotted line). Shorter gates do not reach this fidelity because, within the amplitude bound and the 100-MHz bandwidth, the target
rotations and the selective excitation of the mediator no longer fit in the time left by the conditional phase, which
accumulates only while the mediator is excited: without kernels and low-pass the threshold moves to 80~ns, and to
64~ns with $|A|,|B|\le0.49$~\cite{SM}.
With $T_1$ and $T_2^*$, the simulated fidelity is a plateau at $\approx0.96$ between 88 and 98~ns and
decreases for longer gates, to $0.95$ at 120~ns, $0.89$ at 300~ns and $0.85$ at 400~ns. The 68-ns CZ and the 94-ns CNOT take $0.21$ and $0.29$ of
$\pi/|\zeta_{12}|$.
These durations depend on the amplitude bound: the best measured 80-ns pulse, with each quadrature bounded by $0.2$,
reaches $0.993$ in simulation. Drives on \Qone{} and \Qtwo{} alone can change the direct coupling by shifting the levels that produce it,
but only slightly: in simulation, they give a CZ with $\Favg=0.984$ at
240~ns and a CNOT with $\Favg=0.999$ at 400~ns, compared with 68 and 94~ns with the mediator drive~\cite{SM}. In the same circuit with only the junctions changed, so that both mediator couplings are
$\approx-77$~MHz, the optimized CNOT reaches $\Favg\ge0.999$ at 56~ns instead of 80~ns at the same amplitude bound,
without line kernels and low-pass, and its fidelity with the present $T_1$ and $T_2^*$ rises from $\approx0.96$ to
$\approx0.98$~\cite{SM}.

\textit{Appendix D: Leakage and dephasing.---}Leakage to the second excited states, measured by repeating the gate up to
eight times, is $(0.8\pm0.4)\times10^{-3}$ per gate for the control and consistent with zero for the mediator and the
target, with $2\sigma$ upper limits of $2.6\times10^{-3}$ and $2.9\times10^{-3}$ per gate~\cite{SM}. A frequency jump of the control by $0.5$~MHz shifts its phase by $22^\circ$ over the gate, so that a run averages gates
with different control phases, at a cost of up to $0.7\%$. The Lindblad simulation instead treats the dephasing of the
control as Markovian at the $T_2^*$ of the day ($1.69~\mu$s), which predicts $2.7\%$ from the
control alone, more than the total
incoherent error; since the simulation has no coherent error, it matches the measured fidelity only because this
overestimate compensates for the coherent error that it lacks.
\clearpage
\onecolumngrid
\SMpage{1}
\SMpage{2}
\SMpage{3}
\SMpage{4}
\SMpage{5}
\SMpage{6}
\SMpage{7}
\SMpage{8}
\SMpage{9}
\SMpage{10}
\SMpage{11}
\SMpage{12}
\SMpage{13}
\SMpage{14}
\SMpage{15}
\SMpage{16}
\SMpage{17}
\SMpage{18}
\SMpage{19}
\SMpage{20}
\SMpage{21}
\SMpage{22}
\SMpage{23}
\SMpage{24}
\SMpage{25}

\end{document}